# Where's the beef?
# Cultured meat and the (de)legitimation of a debated innovation in France and Italy

Cinzia Colapinto, Venice School of Management, Ca’ Foscari University of Venice, Italy and IPAG Business School, Nice, France

Monica Plechero, Venice School of Management, Ca’ Foscari University of Venice, Italy

Carlo R. M. A. Santagiustina, INRIA, Paris, France; Sciences Po médialab, Paris, France

**Abstract**

As breakthrough innovations are increasingly debated, their acceptance during the pre-market phase becomes critical in shaping future industrial trajectories. Yet, we still know little about how public debate shapes legitimacy during this phase. We address this gap by explaining how legitimacy is socially constructed through competing public frames. Using topic modelling on media coverage of cultured meat in Italy and France, we show that competing interpretative stakeholders’ coalitions generate contrasting legitimation trajectories, highlighting how national public debate shapes industrial opportunities.

**Keywords**

debated innovation, cultured meat, media, emerging industries, Italy, France

# 1. Introduction

Breakthrough innovations promise to transform existing industries and create entirely new industrial trajectories. Even before they reach the market and an industry emerges, they become the object of competing narratives mobilised by governments, firms, scientists, interest groups, and civil society, framing them as opportunities, threats, or ethical challenges. Artificial Intelligence, gene editing, blockchain, and cultured meat are only a few examples of those types of innovations that simultaneously generate expectations for economic and societal transformation while provoking public debate, ethical concerns, and political contestation. During their early phase of development, neither the industrial trajectory nor the institutional standing of the innovation is settled. Rather, its future is socially negotiated through public debate, in which competing frames influence whether the innovation is perceived as desirable, acceptable, and worthy of support (Suchman, 1995).

Recent research in Innovation and Science and Technology fields has increasingly recognised controversial innovation as a social and contested process (Cisnetto and Barlow, 2020; Coad et al., 2020; Biggi et al., 2022; Glückler, 2026). This literature has substantially advanced our understanding of the risks, ethical implications and unintended consequences associated with innovations underpinning promising new industries, while showing how controversies may redirect innovation trajectories rather than simply obstruct them. However, its primary concern remains understanding how controversial innovations evolve through conflict and contestation. Comparatively less attention has been devoted to how the legitimacy of these innovations is socially constructed during the earliest stages of their development, before markets emerge.

Going beyond technological capabilities and economic dynamics, previous studies in Economic Geography and Sustainability Transitions (Binz and Gong, 2022; Gong et al., 2022; Jolly and Hansen, 2022; Markard et al., 2016) has shown that the development of new industries depends on their alignment with institutional environments and on the support (or resistance) of relevant stakeholders operating within specific regional or national institutional contexts. Accordingly, it explains how emerging industries gain legitimacy as they develop and interact with existing institutions. The unit of analysis, however, is the emerging industry rather than the innovation itself. Comparatively less attention has been devoted to the earlier seed phase, when the legitimacy of the innovation is still being socially constructed through public debate and stakeholder interaction, before markets and industries have taken shape. We refer to and focus on the very initial stage of market development when an innovation is in its nascent form, still being explored and framed by institutional actors and emerging industry stakeholders.

Taken together, the above streams of research leave an important gap in our understanding of innovation-driven industrial change opportunities: We still know remarkably little about how the legitimacy of an innovation is socially constructed, when neither markets nor industries are yet established, and future industrial trajectories remain uncertain. In particular, limited attention has been devoted to how competing public frames and stakeholder interactions shape different trajectories of legitimation (or delegitimation) across national contexts, thereby opening or constraining future windows of industrial opportunity.

To address this gap, we introduce the concept of debated innovation to capture the seed phase of controversial innovations whose future industrial trajectory is still socially negotiated through competing frames (Entman, 1993). Specifically, this paper addresses the following research questions: (RQ1) How do public debates during the pre-market seed phase align stakeholders into competing interpretive coalitions/clusters? (RQ2) To which degree do these interpretive coalitions/clusters and their dynamics differ across national contexts, leading to divergent industrial opportunities?

Debated innovations are clearly evident in the globally emerging alternative proteins industry, where recent innovations are moving toward more sustainable solutions to reduce reliance on animal-based meat proteins (Manning et al., 2023; Soleymani et al., 2024). Among these, cultured meat represents a breakthrough innovation that integrates biotechnology, cellular agriculture, and sustainability science, but so far has been developed only experimentally in a limited number of countries. The legitimation of cultured meat as an innovation supporting the development of a new industry depends strongly not only on its technological advancement and market feasibility, but also on its social acceptance (Soleymani et al., 2024). Policymakers, traditional food industry actors, investors, NGOs and activist groups, and wider society show a variety of opposing stances for or against its advancement. Thus, divergent social interpretations exist regarding the meaning, promises and drawbacks of cultured meat (Moritz et al., 2023; Ryynänen and Toivanen, 2023).

The paper addresses this gap and the need to understand better the formation of national social-cultural frames in relation to a debated innovation. To analyse this issue, we have chosen to compare France and Italy because they are highly specialized in traditional food and meat production but have adopted different institutional responses to this debated innovation (Monaco, 2025). By combining state-of-the-art clustering and topic modeling techniques, we examine (de)legitimation during this seed phase using media coverage and national news discourse. We look in particular at the stakeholders and the frames evoked in this social construction process, by analysing the association patterns of terms and actors in the media discourse.

The paper proceeds as follows. In Section 2, we briefly review the literature on debated innovation, social legitimacy and media frames, and develop a conceptual framework to study legitimation dynamics for a debated innovation. Section 3 describes our methods and data sources. Section 4 presents the results. Section 5 discusses our findings, and Section 6 concludes.

# 2. Literature review

Because Innovation is not only a technological process but also a social one, its future remains uncertain in its earliest stages and subject to multiple, often conflicting interpretations. As Akrich et al. (2002a, 2002b) argue, innovation, when observed in real time, materialises through a multiplicity of heterogeneous actors, interests and decisions whose significance cannot be determined in advance. Rather than following a linear trajectory, innovations evolve through interactions among actors who negotiate their meaning, feasibility and desirability.

Building on this processual understanding of innovation, previous research has increasingly recognised that markets and industries are socially constructed rather than naturally emerging systems (Nenonen et al., 2014; Essen et al., 2023). While this processual understanding provides an important starting point, contemporary debated innovations introduce a qualitatively different challenge. They are increasingly exposed to intense public attention and societal debate from the earliest stages of their technological development, much earlier than markets and institutional arrangements start to be stabilised.

## Controversies and debates around innovation

The literature on the “dark side” of innovation (e.g., Coad et al., 2020; Biggi et al., 2022), as well as the literature on “responsible innovation” (e.g., Stilgoe et al., 2013), underscores the need for regulatory frameworks that incorporate greater public engagement. Some of those recent contributions view the public dialogue as a means to facilitate more constructive technology assessments from the outset and assume that the success of new products/services or technologies depends on their uptake by users (e.g., Stilgoe et al., 2013). However, today, more than in the past, we are living in a time of controversial innovations (Cisnetto and Barlow, 2020; Flores, 2024; Glückler, 2026). Controversial innovations generate competing arguments among heterogeneous stakeholders, whose interactions simultaneously shape both the trajectory of the innovation and its perceived legitimacy; they can be seen as a social process in which innovation and controversy co-evolve through ongoing public debate and contestation, as discussed in Glückler and Eckhardt (2025). We extend this perspective by focusing specifically on the seed stage, where markets and industries have yet to emerge and legitimation and delegitimation unfold through competing frames that influence whether an innovation is perceived as desirable, appropriate, and worthy of societal support.

As technological progress advances and global climate challenges and geopolitical tensions intensify, several recent disruptive innovations promising new sustainable solutions and industrial trajectories make the future uncertain and difficult to predict. General-purpose technologies such as Artificial Intelligence, while having immense transformative potential across fields, are intensely debated today in relation to the creation of dominant power positions, privacy, transparency, and the activation of different stances (Sieja and Wach, 2023; Appio et al., 2025). Technologies such as blockchain help make market transitions more traceable and circular, but they are also debated for their impact on carbon footprints (Bajra et al., 2024). New solutions related to alternative proteins could contribute to decreasing health problems or could become in future solutions to hunger, but also raise ethical questions about the alteration of natural processes and have still unknown consequences, which increase divergent perspectives.

Controversial innovations become, in this respect, “debated innovations” in which there is no clear position for or against an innovation already in place. Public discourse on a debated innovation plays a critical role in the seed phase (Essen et al., 2023), as conflicting perspectives may emerge and divergent frames and stakeholder views can clash, blocking industrial opportunities from the start.

## The societal legitimation of innovation

If public debate shapes the future of debated innovations, the central question becomes how these innovations acquire legitimacy before markets and industries have emerged. Research on emerging industries has consistently shown that technological breakthroughs alone are insufficient to generate new industrial trajectories. Rather, emerging industries progressively increase their fit with existing institutional environments, societal expectations and the interests of relevant stakeholders (Binz and Gong, 2022; Gong et al., 2022; Jolly and Hansen, 2022; Kwak and Yoon, 2020; Markard et al., 2016). Technological revolutions may open new windows of opportunity (Perez, 2010), but whether these opportunities translate into industrial development within a given territorial context depends on whether innovations become recognised as legitimate and worthy of support from a variety of stakeholder groups, ranging from investors to legislators and policy makers.

Existing studies have primarily conceptualised legitimacy as a mechanism that enables the emergence, territorial anchoring and further development of new industries (Binz and Gong, 2022; Gong et al., 2022; Jolly and Hansen, 2022). Accordingly, the unit of analysis is typically the emerging industry, together with the institutional structures and forms of agency that support or hamper its development, rather than the innovation itself. Consequently, the pre-market seed phase is often treated as the starting condition from which industries emerge and eventually become embedded at national or regional level, rather than as the phase in which the legitimacy of the innovation itself is socially constructed. As illustrated in Figure 1, our study shifts attention to this underexplored phase, focusing on the processes through which a debated innovation becomes socially legitimated before markets and industries exist, when technological trajectories remain open and industrial opportunities are still to be determined.

Building on Suchman's (1995, p. 574) definition of legitimacy as "*a generalized perception or assumption that the actions of an entity are desirable, proper, or appropriate within some socially constructed system of norms, values, beliefs, and definitions*", we conceptualise seed-phase legitimacy as the process through which a debated innovation becomes socially recognised as an acceptable and desirable basis for future industrial development. During this phase, legitimacy does not concern the acceptance of an established industry, but the social construction of the innovation's future industrial potential. This shift is captured in our conceptual framework (Figure 1), which connects the seed-phase contestation of a debated innovation to the formation of interpretive coalitions and competing legitimacy frames and to nationally differentiated trajectories of (de)legitimation and delegitimation. Suchman (1995) distinguishes three analytically distinct forms of legitimacy: pragmatic legitimacy rests on the usefulness and self-interested calculations of an audience; moral legitimacy reflects a normative judgement of whether the innovation is the ‘right thing to do’ and/or an alignment with societal values and norms; and cognitive legitimacy concerns the extent to which an innovation becomes understandable reducing uncertainty and making its existence appear increasingly “natural” and self-evident. These three dimensions coexist and can be mobilised by different stakeholders (e.g. political and institutional actors, scientists and experts, civil society and activist groups, business and industry actors, and intermediaries) to either support or contest an innovation[1]. As represented in Figure 1, these stakeholders do not act in isolation: seed-phase legitimacy emerges through their interactions and relationships, as different actors advance, reinforce, or challenge claims in the public debate about the desirability and future potential of the innovation. In the seed stage, legitimacy is continuously negotiated through public discourse, as different stakeholders mobilise pragmatic, moral, and cognitive arguments to (de)legitimise the innovation. For example, incumbent lobbies may mobilise pragmatic arguments concerning economic interests and sectoral impacts; scientists may foster cognitive legitimacy by rendering the innovation more comprehensible and reducing uncertainty; while activists may advance moral arguments concerning animal welfare, sustainability, and societal acceptability. These associations are not exclusive, as the same actors may mobilise different forms of legitimacy depending on their interests and position within the debate.

The process of coalition formation and legitimacy (RQ1 in Figure 1) is inherently collective. As Berger and Luckmann (1966) argue, legitimacy is socially constructed through shared systems of meaning that define what is considered appropriate and desirable. Likewise, studies on socio-technical and sustainability transitions emphasise that legitimacy emerges through the cumulative actions and interactions of multiple actors whose expectations and decisions shape the direction of industrial change (Geels and Schot, 2007; Binz and Gong, 2022; Gherhes et al., 2022). For debated innovations, however, this process becomes even more relevant because societal acceptance is not simply an outcome of industrial emergence; it constitutes a prerequisite for whether industrial opportunities will emerge at all and anchor to a specific national institutional context.

Accordingly, industrial opportunities are not determined solely by technological feasibility or economic potential. They also depend on whether an innovation acquires sufficient societal support to be regarded as an acceptable basis for future territorial industrial development. They also depend on whether innovations become accepted within the institutional, cultural and normative environment. Novel technologies—even when addressing major societal challenges—must therefore be accommodated within territorial cultures, institutional arrangements and existing sectoral specialisations before they can underpin new industrial trajectories (Tziva et al., 2020; Geels and Schot, 2007). In this paper, we focus on the national scale as a specific institutional context (RQ2 in Figure 1), arguing that nationally embedded public discourse and media debates play a central role in shaping whether and how these coalition-based processes generate distinct trajectories of innovation legitimation or delegitimation.

## The media framing of debated innovation

Nowadays, the mediasphere serves as a core element that allows citizens to access information, observe decision-makers, and articulate their opinions (Gerhards and Schäfer, 2010), and, on the other hand, it will enable other actors to convey their frames and messages and shape the development of a particular industry at the country level. We are talking here about a collective process of sense-making that is reflected in public discourse. The mass media play a central role in the public sphere, shaping national public discourse through their selection of issues, voices, and interpretive frames, while also responding (and sometimes resisting) to the efforts of different stakeholder groups to influence public debate and make their perspectives heard (Mallett et al., 2018).

[1] His framework primarily explains the forms that legitimacy can take rather than how these forms emerge during the earliest stages of innovation.

Media and media-framing studies (Pollock and Rindova, 2003; Schultz et al., 2014) examined the collective process that can support the creation of industries, recognizing the role of media as a two-sided platform (Rochet and Tirole, 2003). Indeed, media construct meaning about political, economic and social issues by providing content that reflects and shapes values and beliefs and can dynamically frame the directionality of legitimation of an innovation.

Since its first appearance, cultured meat has attracted media attention and generated strong scientific and media interest (Chriki et al., 2020), but also political discussions and interventions (Monaco, 2025).

We begin with the observation that the creation of industry is the result of collective frame negotiation. Scholars such as Aldrich and Fiol (1994) and Baum and Powell (1995) have claimed that legitimacy can be assessed either by examining the level of awareness of a new activity or by evaluating the public acceptance of an industry. Indeed, the construction of new market categories and industries resembles a social movement in which the media play an essential role in passing on or maintaining frames (Gamson and Modigliani, 1989; Lounsbury, Ventresca and Hirsch, 2003). Through framing, reframing, and exposure, the media can make some companies, products, and/or innovations more understandable and desirable, and thus more legitimate (Suchman, 1995). For many individuals and organisations, the mass media is not only an important source of information about events and issues in their environment, but also a mechanism that shapes long-term beliefs and attitudes, as Alper and Leidy (1969) found.

To better analyse the process, we used media coverage to determine which actors appropriate media spaces and to categorise the topics discussed in a particular phase. To capture the dynamics, we cannot look only at the cumulative number of articles (volume) in the media, but we also need to identify the actors and the frames (Entman, 1993). It is therefore clear that the media is a stage to be studied, where not only frames but also (opinion-based) communities spontaneously form.

As media coverage contains high levels of information generated by opinion leaders such as journalists, industry experts, academics, and politicians, this information is likely to be used as social proof of legitimacy (Pollock and Rindova, 2003). Media act as multipliers, reporting on (de)legitimation in other external contexts and countries and influencing the legitimation process in the seed phase, mostly at the national level. The permeability of the legitimation process underscores the dynamic interplay between national and international actors, which we can capture in the national public debate. Figure 1 summarizes our conceptual approach to the (de)legitimation process at the national level.

*Figure 1- Conceptual framework*

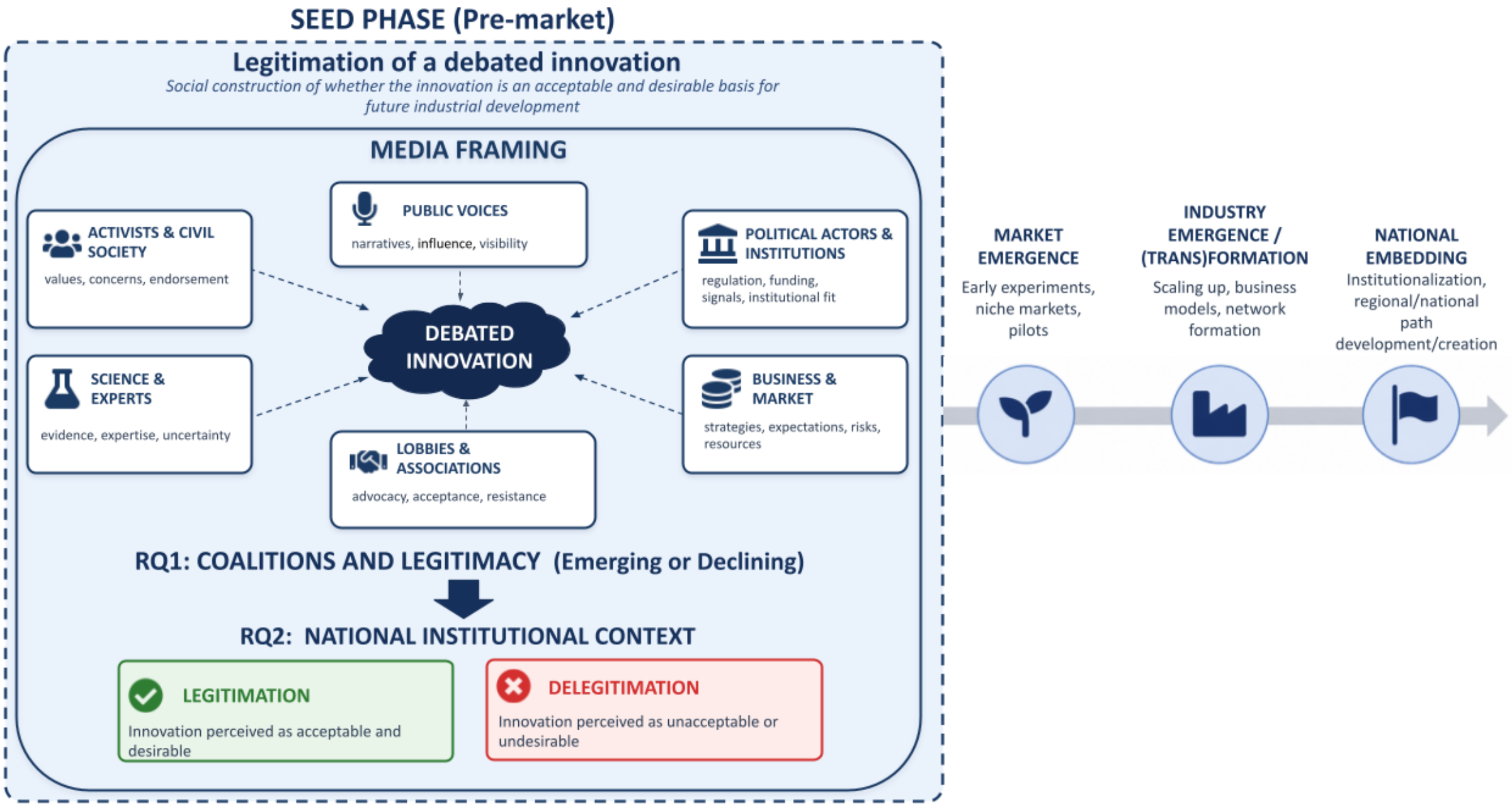

# 3. Methods and Data

This section details the data-collection and analysis strategy and the methods employed in this work. In particular, we highlight the technical and conceptual contributions and the design decisions that characterise this study. Here, we focus on the public debate in French and Italian media sources (see Figure 2 and Table 1). Our assumptions about the role of media frames and information are informed by research on the social legitimation of innovation and industry emergence (Rao, 2004), which emphasizes the influence of social proof (Rao et al., 2001) and by discourse network analysis (Leifeld, 2020), which we (re)operationalize to study how institutional actors and stakeholders are related at the discursive level in the legitimation, through traditional media, of a an innovation, that is cultured meat.

We developed an analytical approach to examine how an innovation is constituted as an object of controversy within and across national media debates. We first identify the actors (e.g., business organisations, lobbies, etc.) that acquire visibility in each national media debate in relation to cultured meat. Then, we trace how these actors are discursively positioned, and related to each other, through recurrent co-mention within the same paragraphs of news, revealing the stakeholder configurations around which the debate is framed and coalitions take shape. Finally, we analyse the content of those paragraphs to identify the issues, narrative cues, and frames through which cultures meat is discussed, evaluated, and contested in relation to each coalition of actors.[2] This allows us to relate the composition of the debate to its relational structure and framing, showing how particular configurations support distinct processes of legitimation and delegitimation.

[2] In this work, the paragraph of news objects is treated as the smallest meaningful context in which actors are connected to one another and to specific interpretations of the innovation.

*Figure 2 - Summary of the steps and operationalization of the analysis*

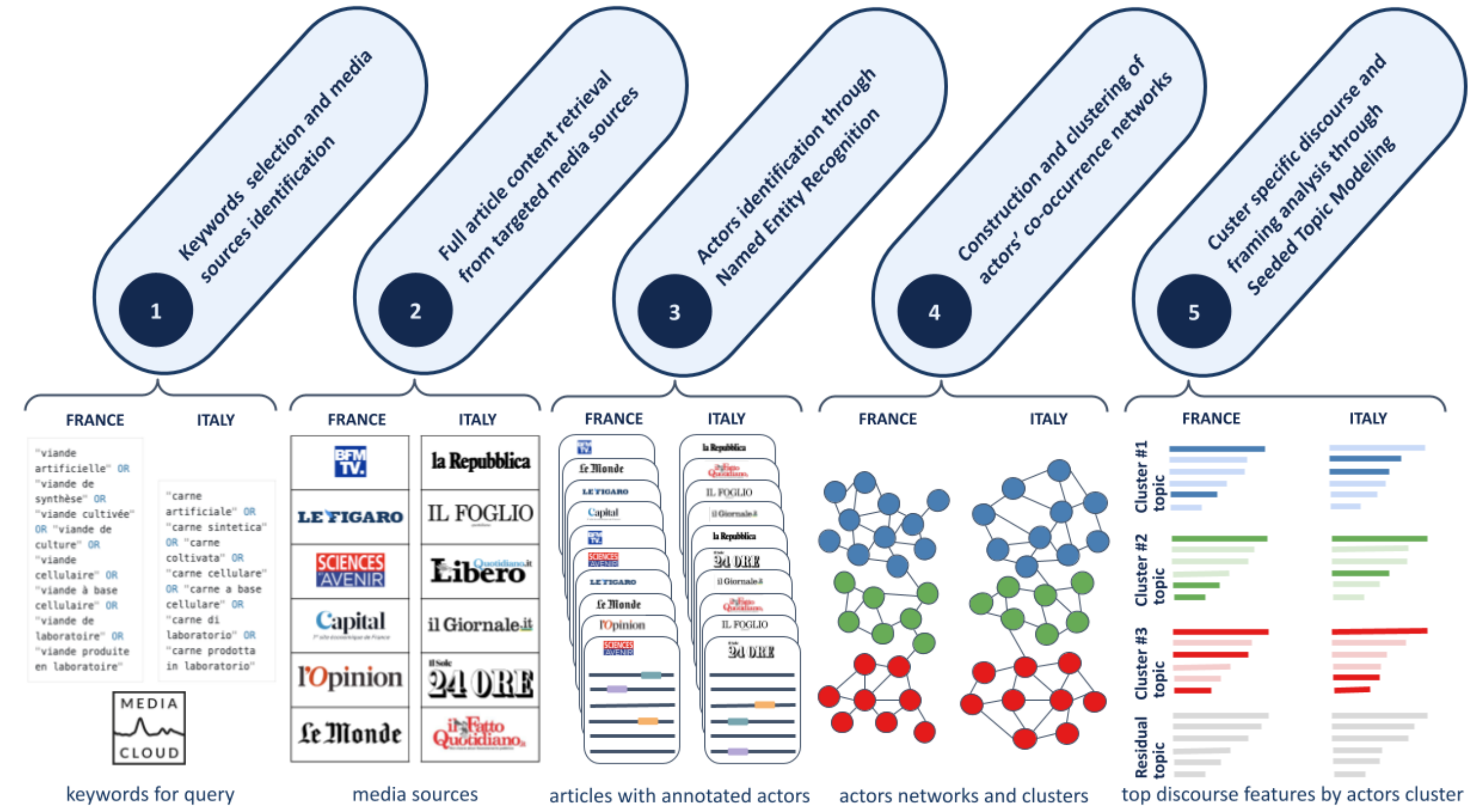

The operationalization of this approach, represented in Figure 2, encompasses five steps:

1. We defined a set of search keywords (see Table A1 in Appendix) for Italian and French language contents. We used them as queries to identify articles on cultured meat published in the two countries over the specified period (2020-2023) via the MediaCloud platform, to capture the timeframe of the first debate. We use the France - National[3] and Italy - National[4] news collections, which contain respectively about three hundred and one hundred and fifty news media.
2. We selected media sources per country based on their primary coverage of the cultured meat debate and retrieved their full articles for our analysis.
3. We applied Named Entity Recognition (NER) with SpaCy to extract and categorize the most frequently mentioned actors (i.e., Named Entities) in the articles, and we manually coded these entities.
4. For each country, we created a Named Entity Co-Occurrence Network (i.e., actors network) to identify relationships among stakeholders mentioned together in the cultured meat debate, and then clustered them using a community detection algorithm.
5. For each country, we implemented a seeded Correlated Topic Model using the previously identified actors clusters as seeds, to explore dominant issues and the way these are framed for each cluster. We also added a residual topic to identify cultured meat topics that were not addressed in relation to the identified clusters.

## 3.1 Data strategy

[3] https://search.mediacloud.org/collections/34412146
[4] https://search.mediacloud.org/collections/34412372

To identify and retrieve news URLs related to the cultured meat debate, we created a native-language dictionary containing several keywords and multi-word expressions in Italian and French to query and filter articles, leaving only those relevant to our investigation.

The query keywords (see Table A1 in Appendix) were manually selected to capture, in the most exhaustive way, the main terms used to define the object of analysis of the targeted innovation discourse, in particular, the “natural vs. artificial” framing of the cultured meat debate. To identify articles matching our query parameters, we used the MediaCloud platform (Roberts et al., 2021), which has been shown to provide fairly comprehensive news coverage and replicability of search results (Alesina et al. 2023). As mentioned above, we only selected articles published between January 1, 2020 and October 1, 2023. In this period, we can observe a peak in 2021, followed by a quieter period in 2022, and, during 2023, the debate becomes lively again. In total, our dataset spans 3 years and 9 months. MediaCloud's extensive collections and news database are used to identify and retrieve links to articles matching the aforementioned query strings, along with other metadata. This first step enabled us to robustly map the cultured meat media landscape by identifying news objects that matched our query parameters and geographic filters, that is France - National and Italy - National news collections.

### 3.2 News collection, annotation and enrichment

After an exploratory analysis of the aggregated news data retrieved via MediaCloud, we selected the six sources with the highest number of articles (in absolute numbers) for each country that matched the search queries, considering only nationally focused media. We filtered out regional media and sources without a national focus, press agencies, news aggregators and blogs. We then manually collected, transcribed, and annotated all news identified by MediaCloud.

To ensure a diverse range of influential perspectives on cultured meat, we identified and selected six primary news outlets per country based on their prominence in the debate, as mapped by MediaCloud. This selection process was guided by the need to identify the most influential national media sources in the MediaCloud collections and to include a variety of political and socio-cultural perspectives to capture the open debate fully. Selected sources are shown in Table 1.

*Table 1: Media sources, by country*

| | | | | | | |
|---|---|---|---|---|---|---|
| **France** | BFM | Le Figaro | Sciences et Avenir | Capital | L’Opinion | Le Monde |
| N. | 146 | 154 | 132 | 99 | 117 | 238 |
| **Italy** | La Repubblica | Il Foglio | Libero Quotidiano | Il Giornale | Il Sole 24 Ore | Il Fatto Quotidiano |
| N. | 378 | 143 | 241 | 364 | 227 | 98 |

Number of paragraphs in retrieved news articles per source and country. The selected sources account for the majority of the cultured meat debate over the three-year study period.

By focusing on the selected sources and manually evaluating and transcribing news objects identified by MediaCloud, we ensured that our dataset was representative of the national media discourse in both Italy and France. We independently verified the suitability of the articles. Then, we cross-checked the selected articles and collectively decided whether to retain them.

Additionally, based on a preliminary investigation through close reading of the articles by the authors, we anticipate that the key entities and actors involved in the debate on cultured meat can be grouped into three main clusters and that these clusters are not strictly tied to the types of named entities (e.g., business and market organizations, industrial experts, lobbies, politicians, parties, scientists, activists, and influencers for example, from the show business or celebrities) or their geographic level (i.e., National, European, Extra-European, etc.); meaning we expect clusters to be inferred through clustering methods to mix different types of actors related to various geographic levels. This pattern emerges from an initial qualitative analysis of the dataset, where other actors appear to be linked to distinct narratives and framings of the cultured meat debate. The first cluster, suggested by our close reading phase, mostly focuses on business opportunities and economic impact, with companies, investors, and market analysts discussing the commercial potential, competition, and financial implications of this emerging industry. The second cluster we anticipate finding is centered on the public sphere and political debate, involving policymakers, lobbyists, advocacy groups, influencers, celebrities and media outlets addressing issues such as public acceptance, ethical and sustainability concerns, and related policy actions. The third cluster relates more to technical and regulatory matters and associated controversies, encompassing scientists, regulatory agencies, legislative bodies, MPs, pressure groups, and experts debating issues such as safety, standards, R&D, pros-and-cons implied by new technologies and innovation challenges related to cultured meat.

### 3.3 Actors network construction and discourse analysis through topic modelling

After transcribing all articles into a tabular format with metadata and manual annotations, through the Spacy library (Honnibal et al., 2020), we applied Part of Speech (POS) recognition, Dependency Relations (Dep.Rel.) parsing and Named Entity (NE) recognition to the collected news articles[5].

After consolidating the actors (i.e., Named Entities) extracted through the NLP pipeline, we manually coded each actor mentioned in the media debate according to its type and geographic scope. The actors categories were: Business, Market and Finance; Countries, Cities, and Places; Industry and Technology; Lobbies and Industrial Associations; Non-Profit, Social, Activists; Politicians, Parties, and Government; Scientists and Research Institutions; Celebrities and Entertainment; and Others. Geographic scope was classified as National, European, Extra-European, or other. This detailed manual coding phase was crucial for a deeper and more nuanced analysis of key actors and stakeholder groups involved in the debate in both countries, and shedding light on their role, influence and positions (see Table

[5] We used a personalized Spacy V3 natural language processing pipeline based on the large-scale news and web models trained for Italian and French. In this way, we were able to extract and consolidate the actors (i.e., Named Entities) mentioned in the collected Italian and French news articles.

3). For each country, we created an actors co-occurrence network at the paragraph level to analyse more in depth the relationships and interactions between the entities mentioned in the news articles. To identify actor clusters with high assortativity (see Table A2), we used the Spinglass community detection algorithm[6] (Csardi et al. 2023). We applied it to our actors co-occurrence networks to uncover, for each country, the three most relevant clusters of entities related to each other through news about artificial meat. The Spinglass community detection algorithm enabled us to identify densely connected subgroups of actors (i.e., communities with high modularity and assortativity) within our two networks (see Table A2). It also allowed us to fix the number of communities to be identified in each network at three for both networks, as informed by our preliminary analysis based on close reading.

To examine for each country the clustering of stakeholders (i.e. Named Entities) mentioned in the cultured meat debate, we plotted for each group a word cloud (see Table 2) where the font size of the actors was proportional to their weighted degree in the network, which corresponds to the total number of paragraph-based co-occurrences with other Named Entities. In this way, we could identify three stakeholder clusters for each country. These stakeholders clusters reveal communities of actors that are often mentioned together. They highlight intertwined groups of actors that, as they are frequently mentioned together, are likely to influence or drive the debate and are strongly connected, as they are referred to in the same paragraphs of the news objects.

To explore media discourse and identify the key issues discussed in relation to each cluster of actors, in each country, we implemented a seeded version of the Correlated Topic Model (CTM) developed by Blei and Lafferty (2006). As features of the topic model we use words, word associations (identified through Dependency parsing), and consolidated Named Entities (see Table A4 and A5 in the appendix).

Also, we use the identified stakeholders clusters as seeds for the topics[7]. This approach enabled us to conduct a focused, group-specific discourse analysis of the cultured meat debate. By initializing our model with the previously identified clusters of co-occurring actors, we enabled a detailed examination of the discourse framing and narratives surrounding each community of actors. We also included a residual topic, initiated with a non-informative uniform prior, to capture issues that were not directly associated with the identified groups of actors.

# 4. Results

Guided by the pragmatic, moral, and cognitive dimensions of legitimacy introduced above, we present our results in two steps. First we map the coalitions of actors that structure the cultured meat debate in Italy and France. Then using a seeded topic modelling approach, we

[6] algorithm implemented in the Igraph library for R

[7] The seeding of the topic model works as follows: at initialization, each seeded topic allocates 25% of the distribution mass evenly among the features belonging to the corresponding named entity (NE) cluster—that is, features that are named entities and have been identified as part of one of the three clusters. The remaining 75% of the distribution mass is uniformly spread across all features. Additionally, we introduce a residual topic with a non-informative (i.e., uniform) prior to account for aspects of the cultured meat debate that are not captured by the NEs in the seeding cluster. This ensures that issues overlooked in relation to the three identified clusters are still captured in our analysis.

identify the discourse and frames through which these coalitions construct or contest the innovation's legitimacy.

## 4.1 Clusters of actors referred to in the cultured meat debate

Table 2 shows that, in both Italy and France, the three clusters represented in word clouds differ significantly in the characteristics.

*Table 2 - Word clouds of Top actors in the media debate by cluster, by country*

| Cluster<br>**Country** | First cluster | Second cluster | Third cluster |
| --- | --- | --- | --- |
| **Italy** | 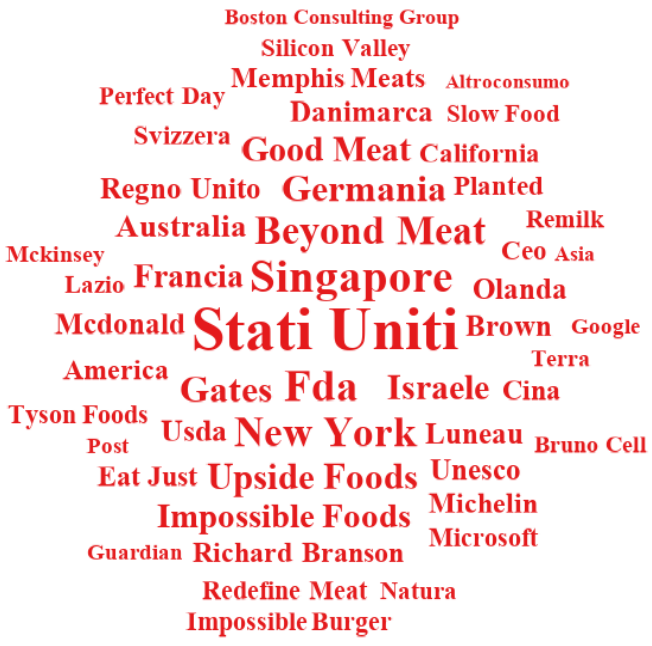 | 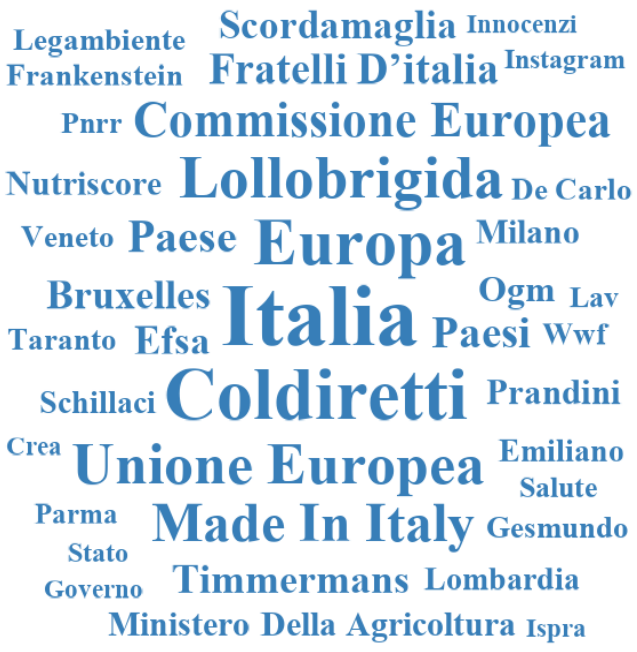 | 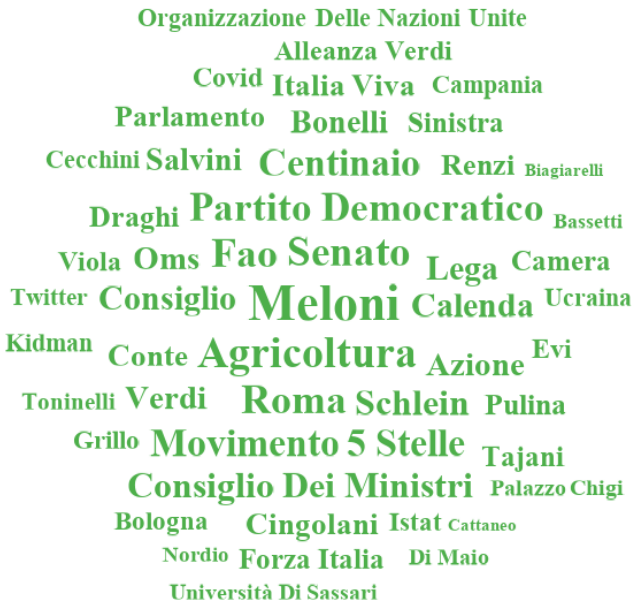 |
| **France** | 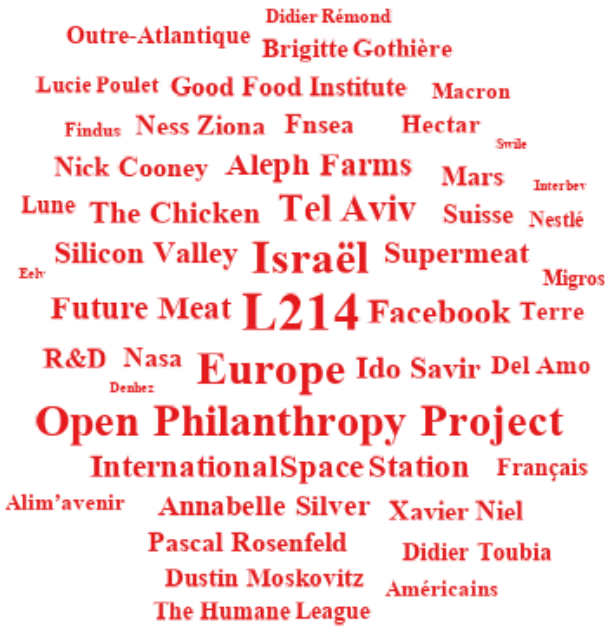 | 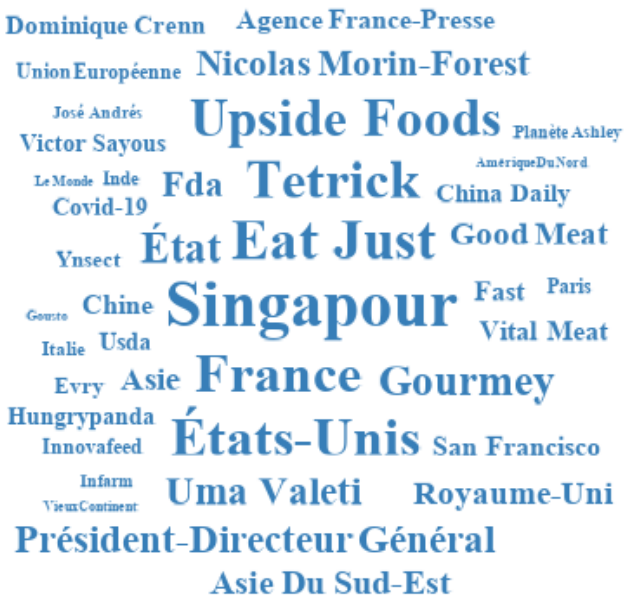 | 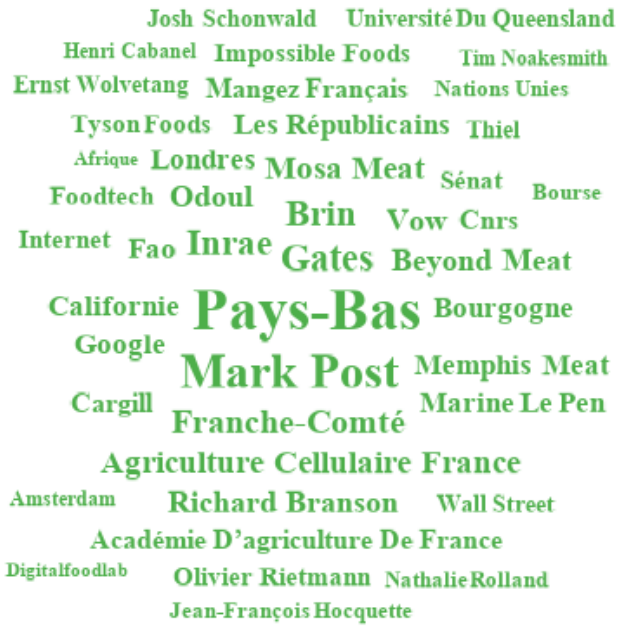 |

Font size proportional to the weighted degree of an actor (i.e., Named Entity) in the country-specific network, which is equivalent to the total number of pairwise co-occurrences (at the paragraph-level) of that actor with other actors mentioned in the news.

The first stakeholders cluster for Italy (see Table 2) focuses on the global debate around international corporate actors, innovation leaders, and the international scenario in which Italy is notably absent. The most prominent actors mentioned in the media debate is the United States ("Stati Uniti"), suggesting a strong focus on the US as a point of reference within Italy's cultured meat discourse. Other significant NEs include Singapore, which indicates attention to this Asian hub of food technology innovation, and Israel ("Israele"), which points to its prominent role in the cultured meat tech sector, being the first country to approve the sale of cultured beef. Additionally, Beyond Meat and Slow Food emerge from our analysis as leading players in the Italian media debate related to this new industry, promoting their innovation efforts in the public debate and advocating investments in alternative-meat options. This cluster illustrates the cognitive dimension of legitimacy (Suchman, 1995): before any moral or economic case is made, cultured meat is rendered comprehensible by anchoring it to already-recognised international reference points (the US, Singapore, and Israel). In Entman’s (1993) terms, this corresponds to a “problem definition” frame.

The second cluster for Italy highlights the confrontational interplay between national interests and broader European regulations and initiatives. The dominant NEs are Italy ("Italia") and the European Union ("Unione Europea"), reflecting the tension between national interests and broader EU policies. Coldiretti, the most powerful Italian agricultural organisation, emphasizes the central role of domestic agricultural lobbies. Lollobrigida, Italy’s Minister of Agriculture, Food Sovereignty and Forest and "Made in Italy" further stress the nationalistic focus, indicating a strong emphasis on preserving Italian traditions and industries against EU regulations. Here the frame shifts from cognitive to moral legitimacy contestation (Suchman, 1995): The actors dispute whether innovation is appropriate within an Italian institutional and cultural order: precisely the ‘tradition is best’ rent-protection narrative that lobbies representing incumbent industries are expected to deploy. This is consistent with existing-industry actors treating legitimation as a threat to their institutional position (Geels and Schot, 2007). The third Italian cluster focuses on the political debate within Italy, marked by confrontational discussions among opposing political parties. Giorgia Meloni, Italy’s Prime Minister and leader of the political party “Brothers of Italy”, stands out, indicating frequent references to her in the Italian cultured meat debate. Other significant NEs include the Senate ("Senato"), agriculture ("agricoltura"), the Five Star Movement ("Movimento 5 Stelle"), and the Italian Democratic Party ("Partito Democratico"). This suggests that the Italian debate is heavily influenced by political elites and their discourse, with a focus on legislative and policy aspects of cultured meat. The involvement of various political parties and governmental bodies also indicates a multi-faceted discussion encompassing regulation, public policy, and political agenda setting (Birkland, 2017).

Similar to Italy's first cluster, France’s first cluster focuses on international startups. Unlike Italy, it includes references to non-profit groups and NGOs active in animal protection. More specifically, the Open Philanthropy Project, now called Coefficient Giving[8], plays a significant role, signaling a strong presence of philanthropic and non-profit funding and initiatives in the French debate. Israel and Tel Aviv are also prominent, suggesting attention towards Israeli technical advancements and contributions in the field. Europe and 1214, referring to a specific article in French legislation that aims to regulate the marketing and sale of cultured meat products, and to the activist blog “L214 Èthique Animaux”, are prominent in this cluster, pointing to animal rights and related activist mobilization (Doré et al., 2023). This cluster encompasses other international initiatives and philanthropic influences active in France. Unlike Italy’s equivalent cluster, this one already blends cognitive framing (international precedent) with an emerging moral frame (animal-rights mobilisation), suggesting that in France multiple legitimacy dimensions are activated concurrently. The second French cluster is focused on startups, entrepreneurial opportunities, and countries investing in the cultured meat sector. Singapore ("Singapour"), United States ("Etats-Unis"), Upside Foods, Eat Just, and Josh Tetrick, CEO of Eat Just, are all very prominent. This suggests a strong focus on leading global forerunners in the cultured meat industry. The presence of these NEs highlights France's interest in global developments and the influence of major companies and figures in shaping the national discourse on cultured meat. Unlike the second Italian cluster, the French national interest appears less central and less contested in the debate, which tends to be more dialogic in relation to other named actors. This low centrality of national interest suggests that France’s institutional environment treats cultured meat as a threat not to be contained nationally, but rather as part of a more permeable, internationally oriented legitimation process (Binz and Gong, 2022). The third French cluster is a mix of forces and influences, including Science, Technology, and related (political) actors. The Netherlands ("Pays-bas") is a dominant NE, reflecting the significant role of this EU country in the emerging cultured meat industry. Mark Post, a key figure in cellular agriculture, is also prominent, indicating his influence in the French debate. Other NEs such as INRAE (the French National Institute for Agriculture, Food, and Environment), cellular agriculture ("agriculture cellulaire"), and Franche-Comté, a region in France, highlight localized discussions and technical issues related to the debate. This cluster highlights a more technically framed debate in France, focusing relatively more on science, academia, and other technical figures. This points to pragmatic legitimacy-building in Suchman’s (1995) sense, where legitimacy is grounded in the exchange relationship between the innovation and its experts or institutional evaluators (INRAE, scientists) rather than in cultural appropriateness or political alignment as in the Italian case.

[8] www.forbes.com/sites/phoebeliu/2025/11/18/billionaires-tuna-moskovitz-coefficient-givings-pooled-open-philanthropy

Table 3 highlights the distribution of NEs by geographical level and shows who is appropriating media space in the two countries. In Italy, local actors dominate the debate except in the first cluster, where business opportunities are discussed; however, the tone of the discourse is often negative. In contrast, the debate in France is more open to the outside world, with a more balanced representation of voices. In relation to our RQ2, we point out that Italian media space is being appropriated primarily by actors defending an existing institutional order (a delegitimation logic), whereas French media space is more evenly shared by actors introducing external reference points (a legitimation logic).

*Table 3 - Media Voices Across Geographical Scopes*

| **Italy** | | | | | **France** | | | | |
| --- | --- | --- | --- | --- | --- | --- | --- | --- | --- |
| Scope<br>**Cluster** | National | European | Extra European | Other | **Cluster** | National | European | Extra European | Other |
| **#1** | 4 | 7 | 41 | 6 | **#1** | 16 | 2 | 25 | 5 |
| **#2** | 37 | 9 | 4 | 6 | **#2** | 14 | 4 | 26 | 2 |
| **#3** | 43 | 0 | 8 | 2 | **#3** | 20 | 7 | 30 | 2 |

Table 4 counts the entities mentioned in the news by their roles within the actors clusters and highlights significant differences between the two countries: the weight of politics and political institutions is much higher in the second and third Italian clusters, thus politics is the main interpretative filter. In contrast, the scientific aspect of the debate is more pronounced in France, particularly in the third cluster. Notably, in the Italian clusters, the weight of the scientific debate is equivalent to that of the national show business and entertainment world.

*Table 4 - Two-entry table with counts of entities by identified Cluster Group and Role, by country*

| **Italy** | | | | | | | | | |
|---|---|---|---|---|---|---|---|---|---|
| Entity role<br>**Cluster** | Business, Market and Fin. | Countries, Cities, and Places | Industry and Tech. | Lobbies and Industrial Asso. | Non-Profit, Social, Activists | Others | Politicians, Parties, and Gov. | Scientists and Res. Institutions | Celebrities and Entertainment |
| **#1** | 19 | 19 | 3 | 3 | 2 | 9 | 2 | 1 | 0 |
| **#2** | 1 | 12 | 0 | 9 | 2 | 8 | 16 | 4 | 4 |
| **#3** | 2 | 4 | 0 | 0 | 3 | 4 | 30 | 6 | 4 |
| **France** | | | | | | | | | |
| Entity role<br>**Cluster** | Business, Market and Fin. | Countries, Cities, and Places | Industry and Tech. | Lobbies and Industrial Asso. | Non-Profit, Social, Activists | Others | Politicians, Parties, and Gov. | Scientists and Res. Institutions | Celebrities and Entertainment |
| **#1** | 11 | 7 | 3 | 4 | 5 | 7 | 3 | 6 | 1 |
| **#2** | 14 | 14 | 3 | 0 | 0 | 5 | 7 | 1 | 2 |
| **#3** | 13 | 10 | 7 | 1 | 4 | 2 | 7 | 15 | 0 |

## 4.2 Discourse analysis of the cultured meat debate through topic modelling

Our country-specific topic model produced three types of outputs that enabled us to analyse the cultured meat debate at distinct levels, confirming our preliminary key findings. First, we could extract the most probable features per topic from the two topic models, providing insights into the most significant terms associated with each cluster in each country. Second, following an approach similar to that proposed in Cruciani and Santagiustina (2023), we could build a set of networks showing the top word features as nodes, and their relations as edges (see Tables A4 and A5 in Appendix), allowing us to capture richer (and more complex) word patterns and narrative motifs characterising each topic for the two selected countries.

As shown in Figure 3a, regarding Italy, the first topic (#1) focuses on international business opportunities and the anticipated economic impact of cultured meat. This is indicated by the prominence of terms like business, opportunity ("opportunità"), and economic issues ("economica"). The countries more frequently mentioned in this topic are the US, Singapore, and Israel, consistent with what we described in the cluster inference phase.

Terms for the second topic (#2) center around "traditional" versus "synthetic" foods and related legislative discourse. This topic signals political gatekeeping, as shown by frequent references to food ("cibo", "alimenti" and "cibi"), insects ("insetti"), and legislative drafting and approval ("ddl", "approvato" and "disegno di legge"). This also reflects the clash between Italian agricultural interests and the European Union. Coldiretti — Italy’s most powerful and traditional food lobby (Lizzi, 2014) — and the Ministry of Agriculture are frequently cited, underscoring their central role in mobilising opposition to cultured meat.

The third topic (#3) focuses on the internal Italian political debate and its opinion leaders. Prominent figures include Giorgia Meloni, Beppe Grillo, and Elly Schlein. Majority and opposition political parties such as the Five Star Movement ("M5S"), the Democratic Party ("PD"), the right and center-right ("destra" and "centrodestra"), the left ("sinistra"), the Greens ("verdi"), and the governing majority ("maggioranza") are prominently represented within this topic. This topic also highlights the Italian government's gatekeeping role, shown by frequent references to the government ("governo"), politics ("politica"), and parties ("partiti").

Finally, for Italy, the residual topic (#4) centers on animals and artificial meat as a biological item. This topic primarily concerns intensive livestock farming and animal welfare. Terms like animal(s) ("animali" and "animale"), well-being ("benessere"), livestock farming ("allevamento"), and products ("prodotti") are prominent. This topic also addresses gas emissions ("emissioni" and "gas") and environmental issues ("ambientali") related to the traditional meat industry. This topic is relevant to our analysis, as it provides insights into "unappropriated" themes and issues that are present in the media debate of each country but that are not associated with the identified actors' clusters.

Read together, the four Italian topics trace a specific legitimation trajectory recalling the three clusters: an initial cognitive frame (international opportunity, topic #1) is rapidly overtaken by moral and political contestation (topics #2–#3), while the residual topic (#4) shows that even the animal-welfare and environmental case for cultured meat is discussed primarily in relation to the existing meat industry rather than as an argument in cultured meat’s favour.

*Figure 3 - Summary of top 50 features by topic and by country*

**a) Italy**

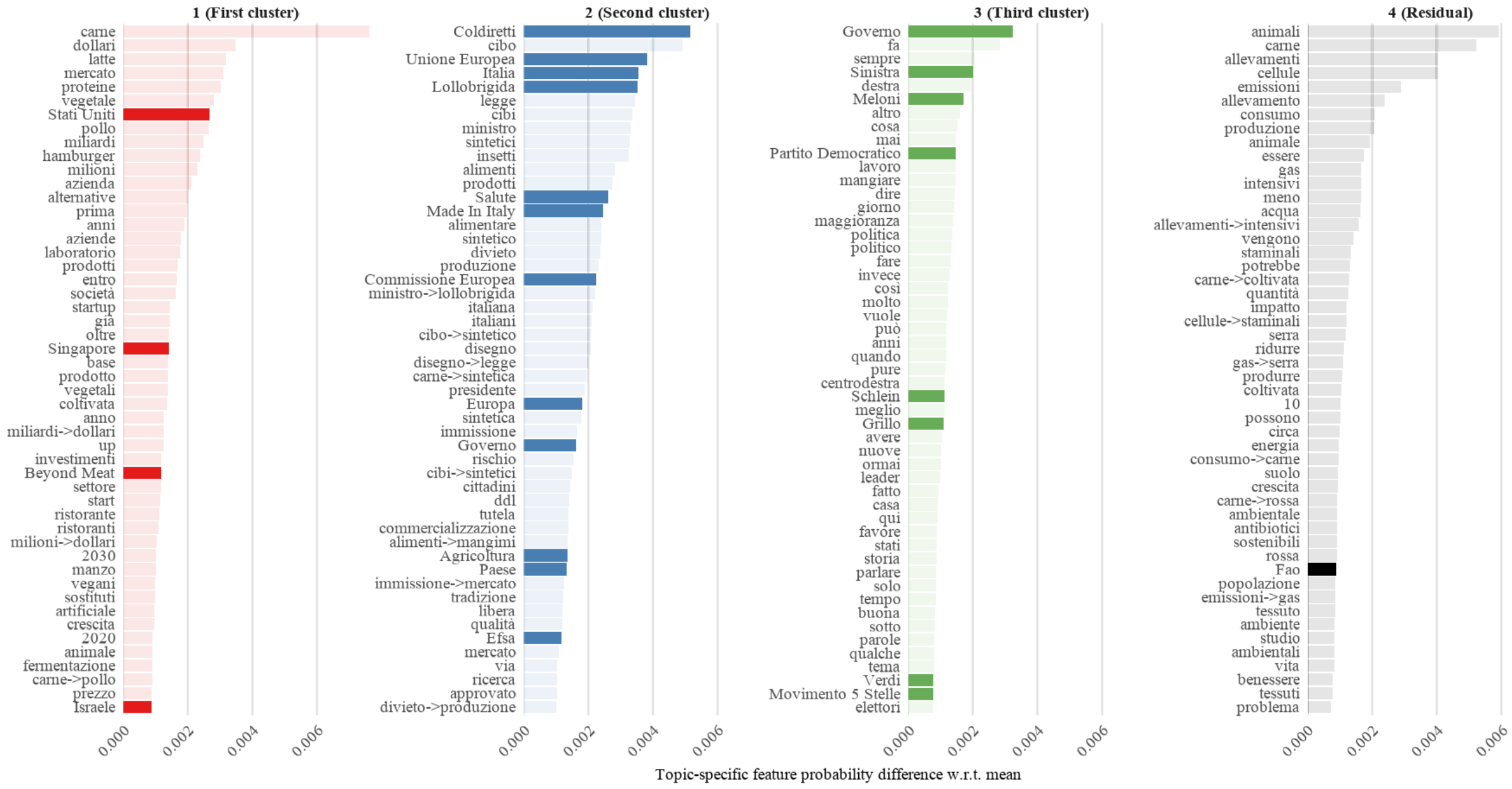

**b) France**

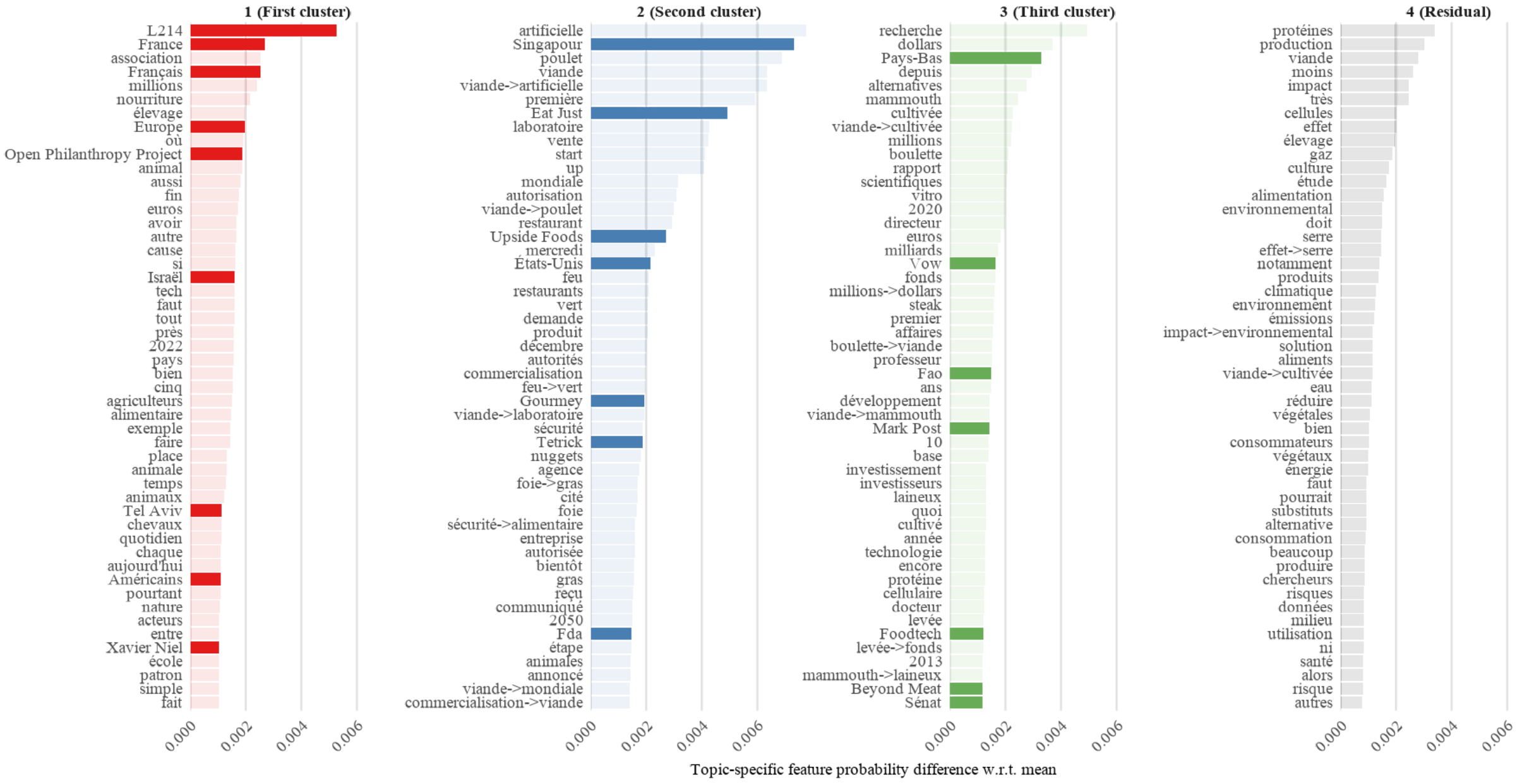

For each country, the columns correspond to topics, with each topic (except the “Residual” one) seeded by one of the actor clusters identified in the actors co-occurrence networks. A topic therefore represents the set of words, associations and narrative cues most strongly linked with the paragraphs in which that cluster of actors appears, allowing us to examine how cultured meat is framed and how discourse is constructed in relation to different groups of actors. Features are ranked according to how much more likely they are within a given topic than their average likelihood across all topics. Non transparent feature probability bars identify actors.

We observe that in Italy, legitimation is being actively foreclosed using a rent-protection dynamic (cf. Aldrich and Fiol, 1994; Baum and Powell, 1995) already operating before an industry even exists (the seed-phase).

Regarding the framing of the different topics for France, as shown in Figure 3b, the first topic (#1) focuses on associations in favor of animal rights and welfare, such as L214 and other associations, as well as on international artificial-meat startups from Israel and the US. The entrepreneurial aspect and influence from abroad are clearly evident. It highlights cultured-meat-related opportunities for markets, with terms like euros, to make room ("faire place"), boss ("patron"), and tech, as well as references to animal rights, with words like animals ("animaux") and nature.

The second topic (#2) focuses on business and innovation and is centered around terms like business ("entreprise") and sale ("vente"). It also covers legal and normative authorisation aspects, with words related to food safety ("sécurité" and "sécurité alimentaire"), and references to authorisations, authorities, and agencies ("autorisation", "autorisée", "autorités", "fda" and "agence"). The topic further signals a "green light" for commercialisation ("feu vert" and "commercialisation"), connecting safety considerations to regulatory and authorisation processes.

The third topic (#3) centers on research and scientists ("scientifiques"), and on related leadership roles, like Professors ("professeur") and Directors ("directeur"), as well as the pharmacologist Mark Post. It also features terms related to technological development ("développement") and investments ("investissement" and "investisseurs"), as well as terms related to the foodtech industry and to political institutions, like the french Senate ("sénat"). prominent political figures (e.g., Marine Le Pen) and parties (e.g., Les Républicains), which appeared among the most frequently mentioned entities in the third stakeholder NE cluster, do not rank among the top words for this topic.

Finally, the residual topic (#4), focuses on aspects related to the environmental impact of the traditional meat industry ("environnemental"), notably greenhouse gases ("effet de serre", "émissions"), climate change ("climatique") and water consumption ("eau"). This topic, which for now is not heavily exploited by any stakeholder group, also touches on nutritional aspects, human well-being, and health risks related to meat consumption ("risque", "risques", "santé", "bien"). We can observe that there is an almost total absence of lobbying related to the traditional meat sector, and this gives space to a more scientific and technical debate.

The French topic structure reveals a relatively sequential process of legitimacy-building across dimensions: moral legitimacy (animal welfare, topic #1) and pragmatic legitimacy (safety and authorisation, topic #2) are established before cognitive legitimacy is developed more fully (topic #3). In contrast to Italy, no topic is organised around defending an incumbent domestic traditional food industry.

Taken together, our results show that seed-phase legitimacy is socially and incrementally constructed, across the different three dimensions (cognitive, moral, and pragmatic) identified by Suchman (1995); the main difference is that, analysing the seed phase, these dimensions are mostly activated by media-visible coalitions of actors rather than by the innovation’s own track record or innovation’s owner. The cluster assortativity results (Table A2) reinforce the role of coalitions: Named Entities cluster into strongly interconnected communities (assortativity of 0.50–0.77 by cluster group, far higher than assortativity by type or geography), indicates that (de)legitimation is a coalition-based process to support a shared frame. These findings allow us to connect with Berger and Luckmann (1966) who described an interactional process based on ongoing conversations among actors who share a ‘subworld’. Our co-occurrence network comes close to observing this process directly: we capture which actors are named together, in the same articles, at the same time, providing a structural trace of the ‘who talks to whom’ mechanism.

# 5. Discussion

Our findings provide clear answers to the key research questions posed in this study.

Regarding RQ1, our findings show that public debates during the pre-market seed phase actively contribute to aligning heterogeneous actors into competing interpretive coalitions. Rather than being organised around formal organisational boundaries or institutional categories, these coalitions emerge through recurring interactions in public discourse and around shared interpretations of the innovation. In this sense, public debate does not merely provide visibility to different stakeholder positions; it actively structures the field by bringing together actors that converge around similar narrative cues and interpretation frames.

Once formed, these interpretive coalitions become the principal vehicles through which legitimacy is socially constructed. Competing coalitions mobilise distinct frames that progressively activate different dimensions of legitimacy. Building on Suchman (1995), our findings suggest that seed-phase legitimacy unfolds through the development of cognitive, moral and pragmatic dimensions of legitimacy. Unlike mature industries, where legitimacy is often grounded in accumulated experience, during the seed phase the aforementioned dimensions are activated primarily through public discourse. Competing coalitions therefore shape whether an innovation is perceived as understandable, appropriate and worthy of societal support before markets and industries have emerged.

The cluster assortativity results reinforce this interpretation. Named entities form highly interconnected communities that cut across organisational categories and geographical scopes, suggesting that legitimation is fundamentally coalition-based rather than actor-specific. In this sense, our findings extend Berger and Luckmann's (1966) social construction perspective by providing an empirical representation of how shared meanings emerge through recurring interactions among heterogeneous actors. Indeed, our discourse network captures their structural traces through systematic patterns of co-occurrence in public debate.

Turning to RQ2, the comparison between France and Italy reveals two contrasting pathways through which legitimacy is socially constructed considering the location-specificity in terms of culture, economy and social-political context. Rather than simply representing two different national cases, the comparison identifies two alternative configurations of stakeholder coalitions and media framing.

France follows a relatively open and internationally oriented legitimation pathway. Scientific organisations, entrepreneurs, international pioneers and civil-society activists jointly activate cognitive, moral and pragmatic legitimacy, generating a trajectory in which cultured meat is progressively framed as a credible future industrial opportunity. International reference points, scientific expertise and regulatory discussions coexist with ethical considerations, creating a relatively plural process of legitimation.

Italy follows a markedly different pathway. (De)legitimation is coordinated primarily by political actors and incumbent agricultural lobby interests, whose framing rapidly shifts the debate from international opportunity towards moral and political contestation. Rather than challenging the technological feasibility of cultured meat, these coalitions frame the innovation as culturally inappropriate and incompatible with the existing institutional order, effectively constraining industrial opportunities before the industry has the chance to emerge into the national territory. Public debate therefore becomes a mechanism through which existing institutional arrangements reinforce defence of rent interests.

Taken together, these findings suggest that different configurations of stakeholder coalitions and media framing generate qualitatively different seed-phase legitimation pathways. Industrial opportunities therefore depend also on how legitimacy is socially negotiated through contextualised competing interpretive coalitions. In this sense national public debate actively shapes whether debated innovations remain viable in the country to future industrial development or become institutionally constrained before markets emerge.

# 6. Conclusion

This paper introduced the concept of debated innovation to explain how legitimacy is socially constructed during the pre-market phase, when markets and industries have yet to emerge and future industrial trajectories remain uncertain.

Using the case of cultured meat in France and Italy, we show how the public debate actively shapes legitimation through competing interpretive coalitions that construct alternative trajectories of legitimation and delegitimation in the two different national institutional contexts.

Our findings contribute to the literature in three main ways.

First, we extend the emerging literature on controversial innovation (Cisnetto and Barlow, 2020; Glückler and Eckhardt, 2025; Glückler, 2026) by shifting attention from controversy itself to point to the debated process through which legitimacy of an innovation is socially constructed before markets emerge. While previous studies have primarily explained how controversies redirect innovation trajectories, our findings show that an equally important process precedes this stage: the social construction of legitimacy through competing public frames that can open or close windows of opportunity. We therefore conceptualise debated innovation as a distinct pre-market phase in which the future of an innovation is socially negotiated through public debate.

Second, we complement the literature on emerging industries and industry legitimation (Binz and Gong, 2022; Gong et al., 2022; Jolly and Hansen, 2022; Markard et al., 2016) by shifting the analytical focus from the legitimation of emerging industries to the legitimation of innovations. Existing research has primarily examined how industries progressively acquire legitimacy as they become institutionally embedded. Our findings demonstrate that many of these institutional dynamics begin considerably earlier. We therefore argue that the pre-market seed phase should be recognised as a distinct stage of industrial development in which future industrial opportunities are socially constructed.

Third, our findings identify competing interpretive coalitions as the principal mechanism through which debated innovations acquire—or fail to acquire—legitimacy. Rather than acting independently, heterogeneous stakeholders align around shared interpretive frames that progressively activate different forms of legitimacy (Suchman, 1995). Public debate therefore becomes more than a communication arena: it is the mechanism through which industrial opportunities are either opened or constrained before markets emerge.

Methodologically, this study demonstrates how discourse analysis, community detection and seeded topic modelling can be combined to identify interpretive coalitions and their framing dynamics. This approach, although instrumental to the objectives of the present article can be easily transferred to other empirical settings, offering a novel operational tool for investigating other debated innovations characterised by intense public contestation during their early development.

Future research could further explore whether different types of debated innovations generate distinct legitimation pathways, and examine how these pathways evolve beyond the pre-market seed phase as markets, industries and institutional arrangements gradually emerge in a country. Extending the analysis to other technological domains and national contexts would also help assess the broader applicability of the proposed framework.

## Data availability statement

The data that support the findings of this study are available on request from the corresponding author.

## Disclosure statement

No potential conflict of interest was reported by the authors.

# Appendix A

*Table A1: Search keywords used for querying MediaCloud and retrieving news links*

| French dictionary | Italian dictionary | English translation |
| --- | --- | --- |
| viande artificielle | carne artificiale | artificial meat |
| viande de synthèse | carne sintetica | synthetic meat |
| viande cultivée | carne coltivata | cultivated meat |
| viande de culture | carne di coltura | cultured meat |
| viande cellulaire | carne cellulare | cell(ular) meat |
| viande à base cellulaire | carne a base cellulare | cell(ular)-based meat |
| viande de laboratoire | carne di laboratorio | lab(oratory) meat |
| viande produite en laboratoire | carne prodotta in laboratorio | laboratory-produced meat |

*Table A2 - Named Entities network assortativity by variable and by country*

| assortativity by country | Type | Geo | Entity role | Cluster Group |
| --- | --- | --- | --- | --- |
| Italy | 0.06766495 | 0.09197865 | 0.2665987 | 0.5028765 |
| France | 0.08709241 | 0.1915674 | 0.256499 | 0.7734863 |

As the table A2 above shows, the assortativities by type of the Named Entity networks of Italy and France are positive and very low (IT: 0.06766495, FR: 0.08709241), this means that for both countries Named Entities tend to co-occur slightly more frequently in news article paragraphs together with other Named Entities of the same type, rather than with Named Entities of different types. Also, the assortativities of the two networks by entity role are positive (IT: 0.2665987, FR: 0.256499), this means that for both countries Named Entities tend to be mentioned relatively more frequently together with other Named Entities with the same role, rather than with Named Entities with different roles. The assortativity by geographic area is higher for France (FR: 0.1915674) than for Italy (IT: 0.09197865), this means that in France Named Entities tend to be mentioned more frequently together with other Named Entities with the same Geo labels, with respect to Italy.

An the other hand, the assortativity of the Cluster Groups, identified through the spinglass community detection algorithm, are in both cases much higher than all other assortativities, being very high for France (0.7734863) and rather high for Italy (0.5028765). Meaning that, as desired, our clusters provide for both countries a good segmentation of the Named Entity networks into three communities, which exhibit strong within community interconnectedness, with respect to between community interconnections.

T*able A3 - Pearson's Chi-squared test with simulated p-value (based on 10000 replicates)*

| **Country** | Variable 1 | Variable 2 | X-squared | p-value |
| --- | --- | --- | --- | --- |
| **Italy** | Cluster Group | Type | 26.19 | 0.0003 |
| **France** | | | 3.2336 | 0.5222 |
| **Italy** | | Geo | 56.267 | 1 |
| **France** | | | 4.6048 | 0.6166 |
| **Italy** | | Entity role | 87.424 | 0.0001 |
| **France** | | | 37.846 | 0.0034 |

Pearson's Chi-squared tests show that for both Italy and France, Cluster Groups appear to be linked to Entity role labels (at the 0.01 confidence level). On the other hand, for France we don’t have enough evidence to claim that Named Entities’ Cluster Groups and Type labels, as well as Cluster Groups and Geo labels, are dependent. Whereas, for Italy, Cluster Groups and Type labels also appear to be linked (at the 0.01 confidence level).

*Table A4 - Topic word networks for Italy*

**Topic 1 - Seeded with actors in the First cluster**

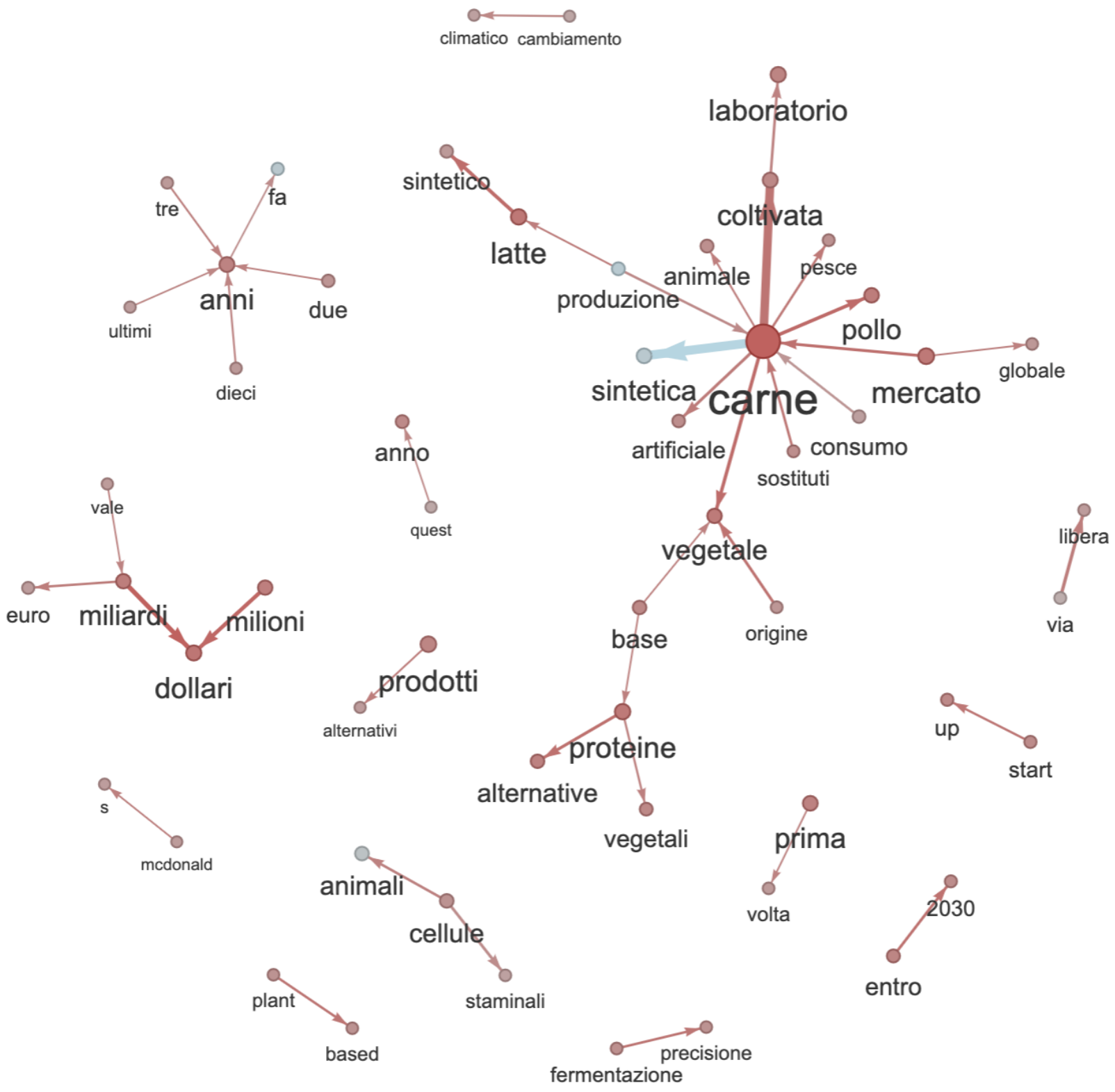

**Topic 2 - Seeded with actors in the Second cluster**

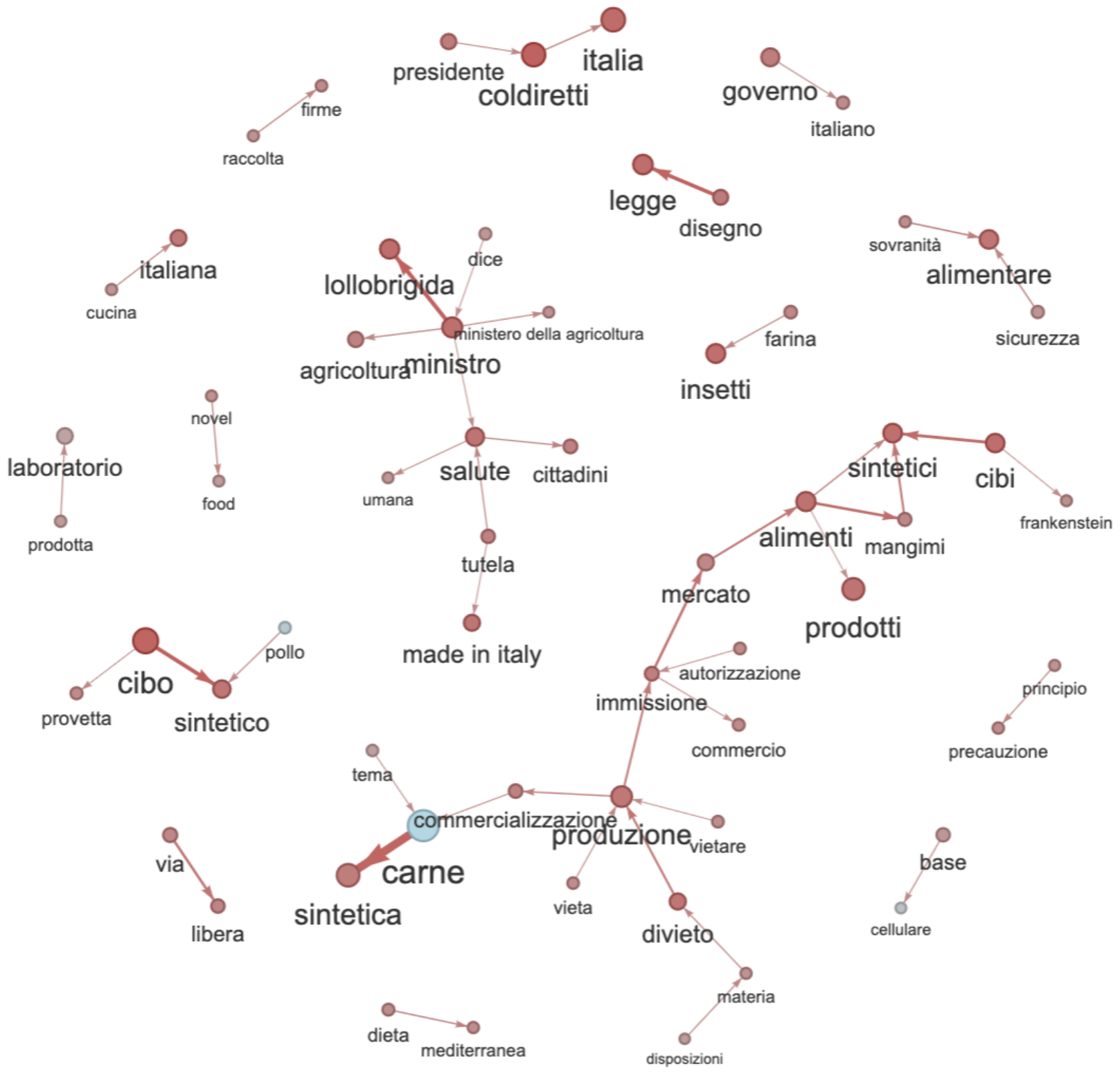

| Topic 3 - Seeded with actors in the Third cluster | Topic 4 - Residual |
| --- | --- |
| 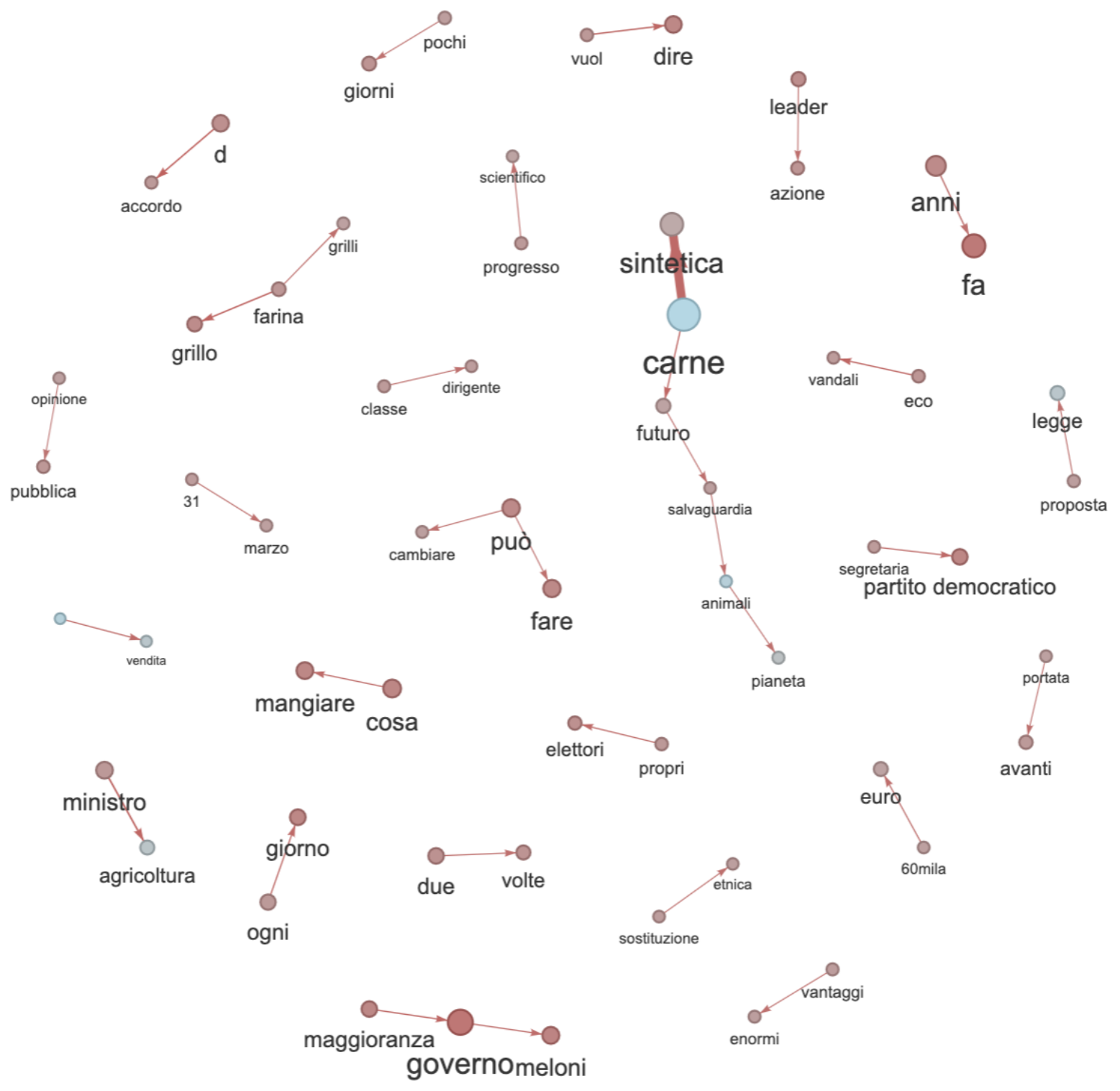 | 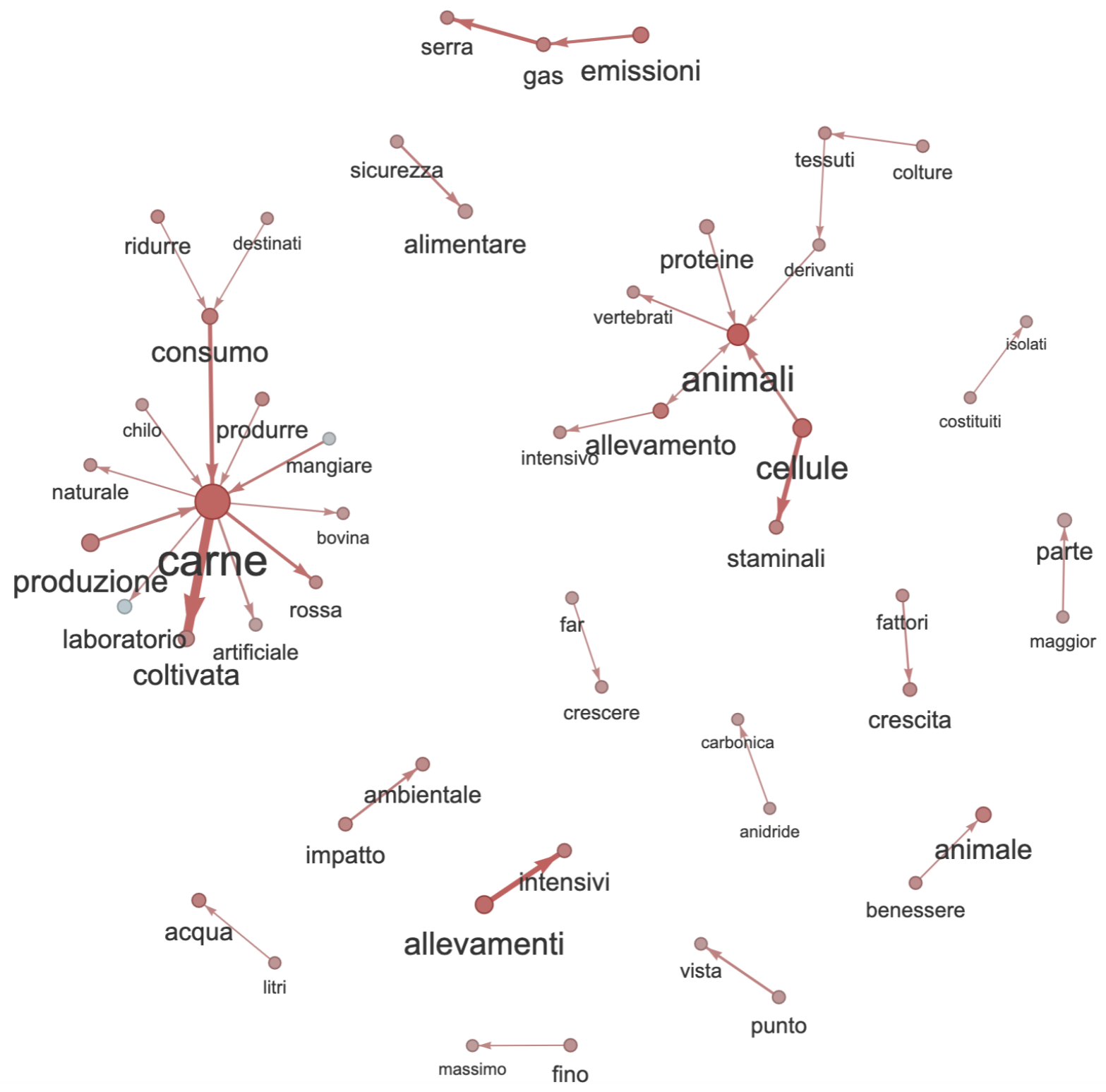 |

Nodes filtered (0.99 percentile threshold) by prob. difference with respect to mean probability of features for all topics. The color scale, ranging from blue (negative extremum) to red (positive extremum), represents the difference between the topic-specific feature probability and the average feature probability across all topics.

*Table A5: Topic word networks for France*

| Topic 1 - Seeded with actors in the First cluster | Topic 2 - Seeded with actors in the Second cluster |
| --- | --- |
| 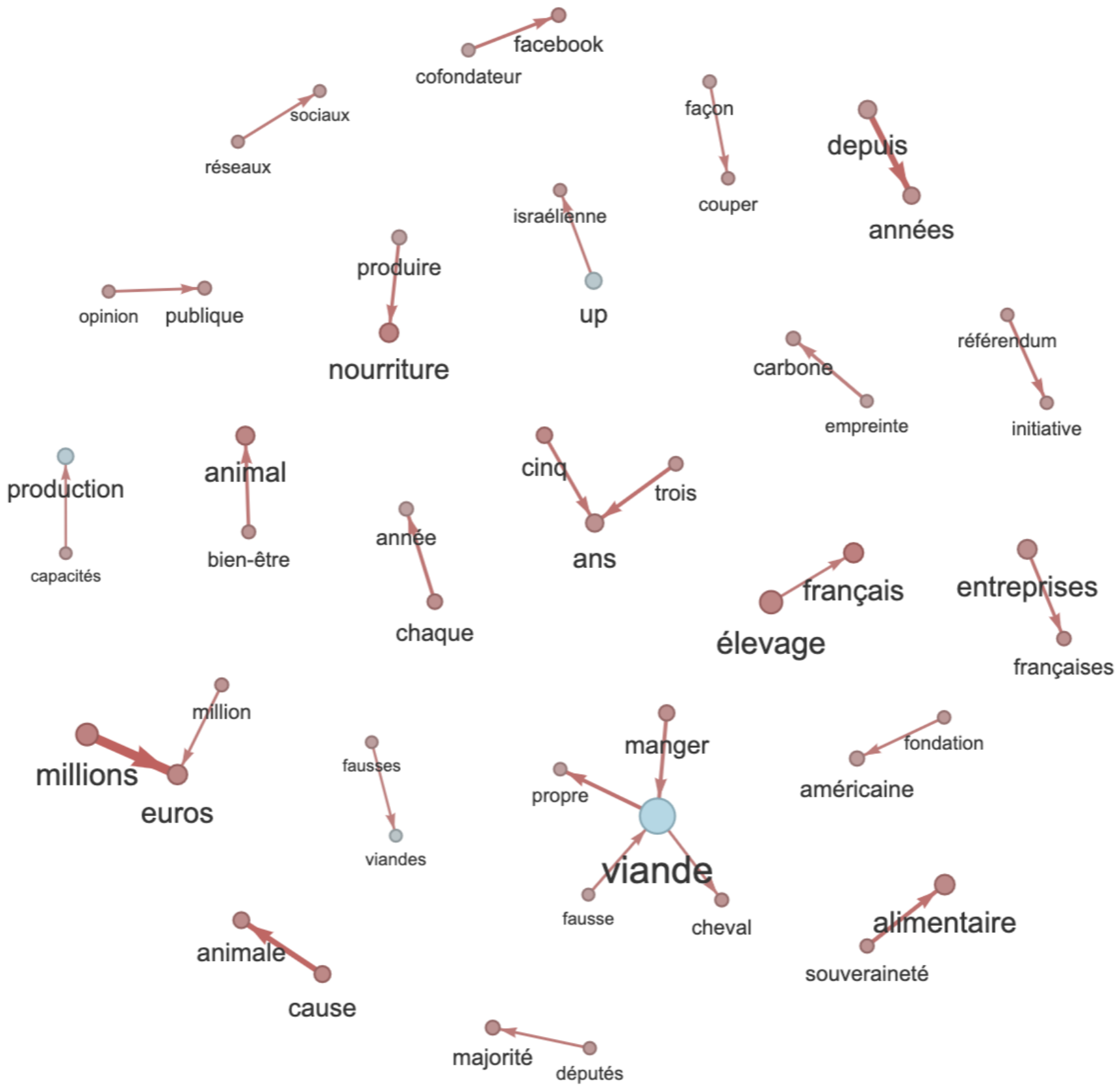 | 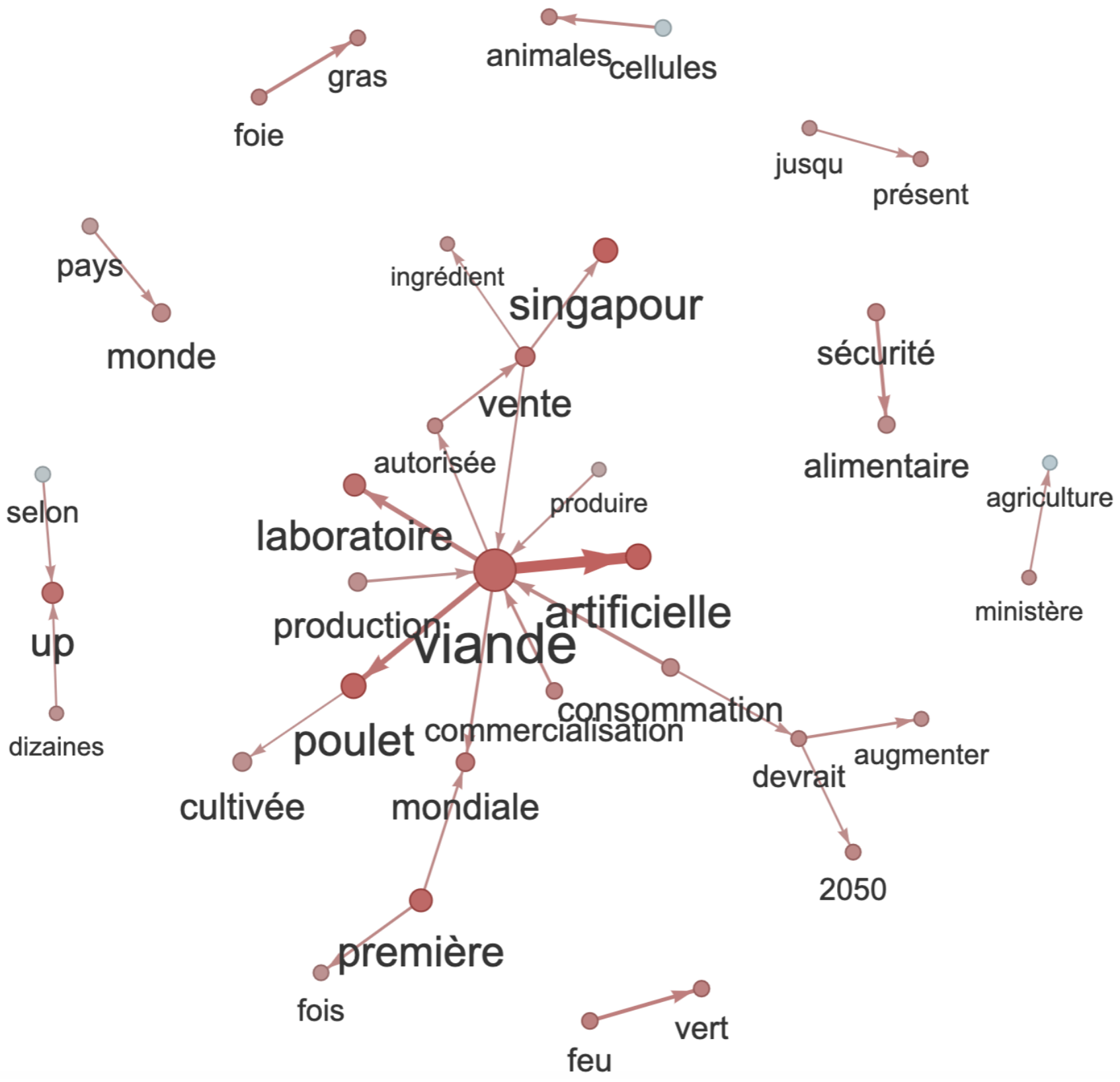 |

| Topic 3 - Seeded with actors in the Third cluster | Topic 4 - Residual |
| --- | --- |
| 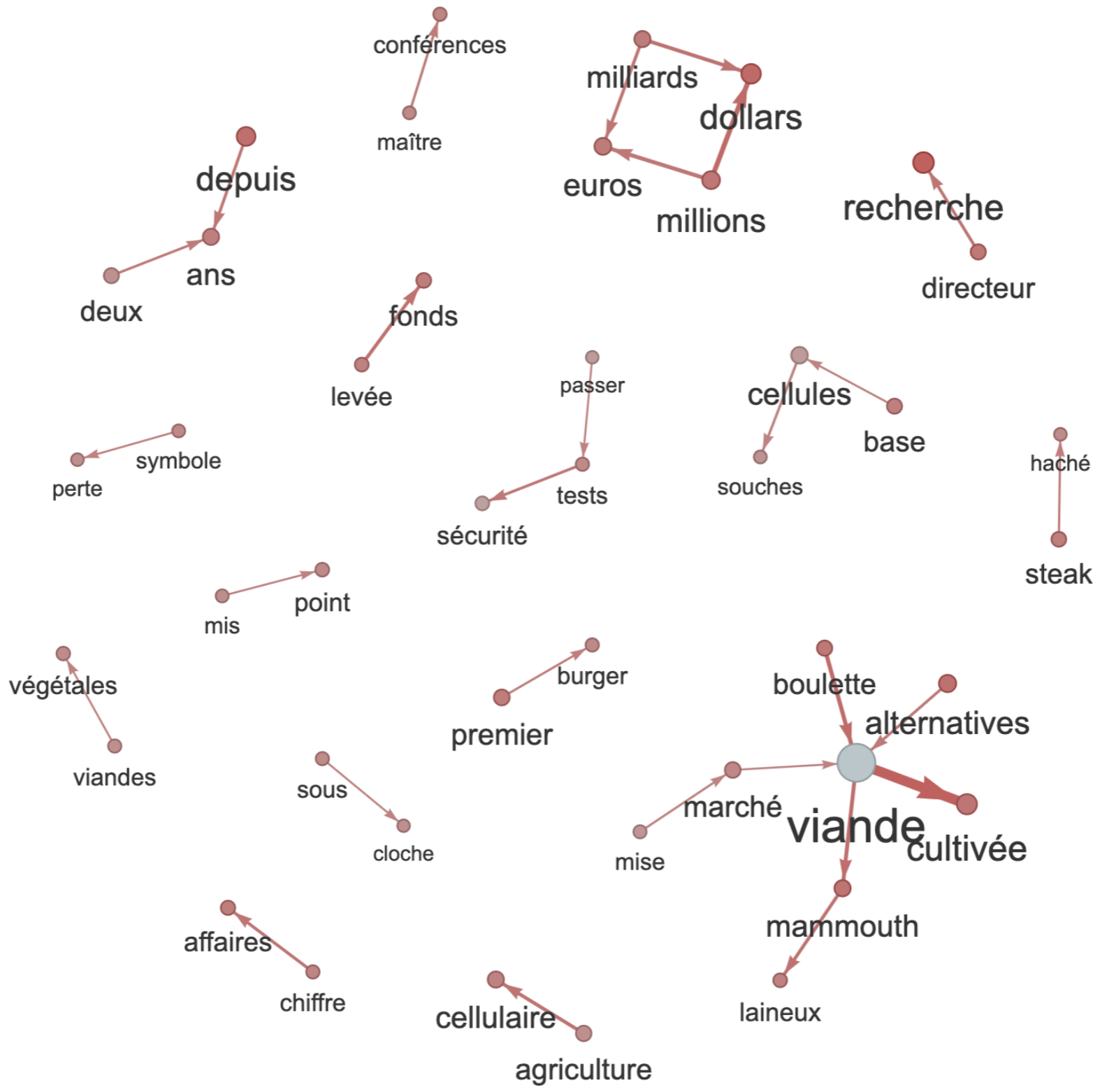 | 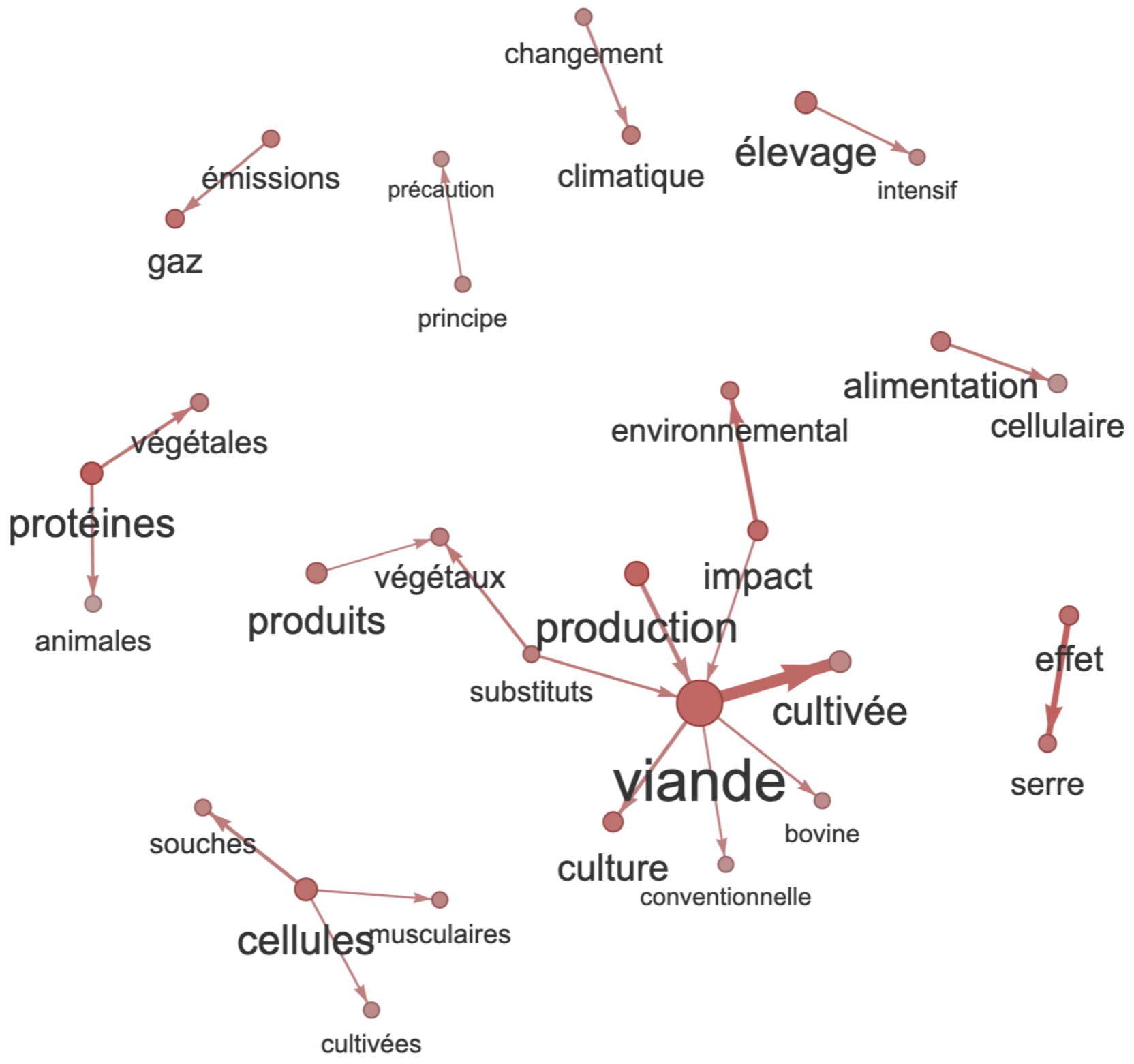 |

Nodes filtered (0.99 percentile threshold) by prob. difference with respect to mean probability of features for all topics. The color scale, ranging from blue (negative extremum) to red (positive extremum), represents the difference between the topic-specific feature probability and the average feature probability across all topics.